\PassOptionsToPackage{dvipsnames}{xcolor}
\documentclass[twocolumn]{biophys-new}
\usepackage[utf8]{inputenc}
\usepackage{graphicx}
\usepackage{xcolor}
\usepackage[normalem]{ulem}
\usepackage{cancel}
\usepackage{hyperref}
\hypersetup{colorlinks=true,allcolors=cyan!70!black}
\usepackage{booktabs}
\usepackage{tabularx}
\usepackage{amsmath} 
\usepackage{colortbl}
\usepackage{tcolorbox}

\makeatletter
\newcommand{\setrefname}[1]{\def\@currentlabelname{#1}}
\makeatother
\definecolor{pumpkin}{rgb}{1.0,0.4,0.0}
\definecolor{midnight}{rgb}{0.003921569,0.098039216,0.576470588}
\definecolor{saphire}{rgb}{0.0,0.196,0.372549}
\definecolor{crimson}{rgb}{0.75686,0,0.262745}
\definecolor{capri}{rgb}{0.0,0.768627,0.8745098}
\definecolor{amber}{rgb}{0.95686,0.66666667,0.0}
\definecolor{plum}{rgb}{0.50588,0.007843,0.3843137}
\definecolor{cerulean}{rgb}{0.0,0.568627,0.70980}
\definecolor{ruby}{rgb}{0.83137,0.0,0.4470588}

\newcommand{\fig}[1]{\textbf{Fig.~\ref{#1}}}
\newcommand{\eq}[1]{\textbf{Eq.~\ref{#1}}}

\newcommand{\sctn}[1]{\textbf{\nameref{#1}}}
\newcommand{\tbl}[1]{\textbf{Table~\ref{#1}}}

\newcommand{\abs}[1]{\left| #1 \right|}

\title{Bridging-Induced Phase Separation Creates a Physical Memory of Transcriptional States}
\author[1]{Nishwal Gora}
\author[2]{Zahra K. Valei}
\author[2]{Davide Marenduzzo}

\affil[1]{Cavendish Laboratory, University of Cambridge, Cambridge, United Kingdom}
\affil[2]{School of Physics and Astronomy, University of Edinburgh, Edinburgh, United Kingdom}

\runningauthor{Gora, Valei and Marenduzzo}
\runningtitle{Physical Memory of Transcriptional States}
\papertype{Article}

\begin{document}

\begin{frontmatter}

\begin{abstract}
Cellular differentiation transforms genetically identical cells into distinct cell types through coordinated changes in gene activity and three-dimensional chromosome organisation. 
But how these changes are related to each other remains unclear.
Here, we simulate differentiating stem cells using a chromatin polymer model with switching transcription factors that drive bridging-induced phase separation (BIPS).
% Using a chromatin polymer model with switching transcription factors that drive bridging-induced phase separation (BIPS), we study the interplay between changes in transcription and changes in chromatin structure as stem cells differentiate.
% During this process,
We find that, as cells differentiate, transcriptional clusters (or factories) form and reorganise, creating a three-dimensional network of contacts between transcription units.
% This network provides a physical basis for transcriptional memory: the persistence of distinct expression patterns despite ongoing molecular fluctuations, which characterises differentiated cells.
% As the network forms, cells progressively lose plasticity. We call this transcriptional fossilisation.
As this network forms, silenced genes are rarely reactivated and cells progressively lose plasticity, a process we call transcriptional fossilisation. Thus, this network provides a physical basis for transcriptional memory, and suggests that disrupting transcriptional clusters could restore plasticity.
\end{abstract}

\begin{sigstatement}
Differentiated cells maintain stable gene expression patterns over long timescales despite continual molecular turnover and stochastic transcription. While epigenetic memory is traditionally attributed to biochemical histone modifications, whether three-dimensional chromosome folding contributes to cell-state stability remains underexplored. Using polymer physics simulations of chromatin and switching transcription factors, we demonstrate that bridging-induced phase separation converts initially dynamic, noisy transcriptional patterns into committed ON and OFF states. As transcriptional clusters, or factories, reorganise during differentiation, gene reactivation is suppressed, encoding stochastic transcriptional choices into a persistent three-dimensional network. This physical mechanism, which we term \textit{transcriptional fossilisation}, offers a structural basis for transcriptional memory and explains how nuclear architecture stabilises cell identity.
\end{sigstatement}
\end{frontmatter}

\section*{Introduction}

The process of cellular differentiation raises a fundamental question in biophysics: how can genetically identical cells acquire and maintain distinct identities? For instance, stem cells, liver and skin cells all share the same DNA sequence, yet exhibit markedly different patterns of gene expression, which we refer to as ``transcriptional programmes''. These differences are accompanied by extensive changes in three-dimensional chromatin organisation, and dysregulation of this higher-order nuclear architecture is linked to developmental disorders and human disease~\cite{Willemin2024,Kempfer2020,Misteli2010}. Differentiated cell identities can also be remarkably persistent, with characteristic transcriptional programmes maintained through many rounds of cell division~\cite{Dodd2007,Michieletto2016}. Understanding how such states are established, selected and stabilised therefore requires explaining not only how transcription changes during differentiation, but also how a cell retains a memory of its identity.

% A useful framework for describing this problem is the Waddington landscape, in which cell states are represented as attractors separated by barriers, and differentiation corresponds to transitions between these states~\cite{waddington2014strategy,Goldberg2007,Wang2011}.
A useful schematic for this problem is Waddington's landscape, in which cell identities are pictured as stable states, and processes such as differentiation as transitions between them~\cite{waddington2014strategy,Goldberg2007,Wang2011}. It is not sufficient for a cell simply to reach a differentiated state; the latter must also be stable enough to resist the continual fluctuations associated with molecular turnover, stochasticity in transcription, and semiconservative replication. Recent work suggests that transcriptional clusters, or transcription factories~\cite{Papantonis2013,Cook2018}, themselves contribute to the long-term stability of cell fate~\cite{Cook2026,Cook2026b}.

The stability of cell identity can be understood through the physics of memory. In physical systems, persistent memory can emerge when collective interactions give rise to many long-lived states.
A system that settles into one of them remains there for a long time and therefore retains a memory of its configuration.
The same principle also underlies the Hopfield model of associative memory~\cite{Hopfield1982}.
There, collective interactions generate stable states reminiscent of the long-lived metastable states of a spin glass~\cite{Keim2019}.
% Each of these metastable states can be thought of as a memory, which can be retrieved by starting within its associated basin of attraction.
Each of these states can be thought of as a memory, which can be retrieved by starting from a configuration similar to it.

In biophysics, polymer models have been widely used to predict large-scale three-dimensional chromosome folding from epigenetic states and binding interactions~\cite{Chiang2024,Barbieri2013,Chiariello2016,Bianco2017,Bianco2018,Macpherson2018,Kadam2023}. In the context of cell identity, biophysical models have focussed on epigenetic memory in chromatin coming from biochemical marks, such as histone acetylation and methylation~\cite{Dodd2007,Michieletto2016,Jost2018,Michieletto2018,Sandholtz2020,Katava2022,Owen2023}. In those models, information on the activity of a set of genes is stored through the propagation, recolouring or biochemical modification of such chromatin marks. 

However, within the same polymer-model framework, transcriptional memory could also arise from the physical reorganisation of chromatin into a long-lived three-dimensional structure (i.e., a network of contacts). Here we explore this alternative structural mechanism, and use computer simulations to ask whether and under which conditions three-dimensional chromatin organisation can provide a physical basis for transcriptional memory.
Using Langevin dynamics simulations of a heterogeneous chromatin polymer coupled to switching transcription factors, we show that bridging-induced phase separation (BIPS) can transform an initially flexible, plastic transcriptional programme~\cite{Ma2025} into a persistent differentiated state. BIPS arises from the generic tendency of multivalent chromatin-binding proteins to cluster~\cite{Brackley2016b,Brackley2017,Brackley2020,Ryu2021}.
During this process, %independent realisations first diverge towards different transcriptional configurations, while subsequent 
cluster formation and reorganisation in three dimensions suppress transitions between alternative states.
We therefore propose that BIPS can act as a physical memory mechanism. Stochastic transcriptional choices made during differentiation become encoded in the three-dimensional cluster network, which makes them harder to reverse.
We refer to this progressive loss of transcriptional accessibility as ``transcriptional fossilisation''.

Our simulations also capture the stochastic nature of transcription~\cite{Brackley2021}, as fluctuations in transcription-factor binding can generate substantial cell-to-cell variability, often referred to as transcriptional noise~\cite{Chiang2025}. Additionally, fluctuations in stochastic transcription-factor binding to chromatin govern how individual transcription units transition between active and inactive states over time, which is relevant to understanding the dynamics of transcriptional bursting~\cite{Donovan2019,Tunnacliffe2020,Bartman2016,Brackley2021,Ancona2019}.
Thus, we suggest that the same physical clustering mechanism that organises transcription may simultaneously regulate both single-cell bursting dynamics and population-level noise.

%chromatin memory and epigenetic memory difference with previous work~\cite{Michieletto2016,Dodd2007,Jost2018,Michieletto2018,Ancona2020,Brackley2021,Cook2026,Cook2026b}

\section*{Methods}
\label{sec:methods}

To quantitatively study how BIPS shapes transcriptional dynamics during cell-state progression, we use Langevin dynamics simulations of a coarse-grained system comprising chromatin and transcription factors (TFs).
Chromatin is represented as a heterogeneous bead-and-spring polymer, while TFs are modelled as diffusing particles that bind selectively to chromatin.
These interactions allow TFs to bridge chromatin segments, thereby driving BIPS~\cite{Brackley2013,Brackley2016b}. %[Briefly, multivalent binding of chromatin by TF increases local concentration of binding sites, which recruits further TF giving clustering, and microphase separation in the presence of both non-specific and specific chromatin-TF interactions~\cite{Brackley2016b}.]

We then introduce controlled changes in chromatin accessibility and TF
composition to model differentiation and its gradual progression.

\subsection*{Coarse-Grained Chromatin--TF Model}
\label{sec:model_overview}

\begin{figure}[tb]
     \centering
     \includegraphics[width=\linewidth]{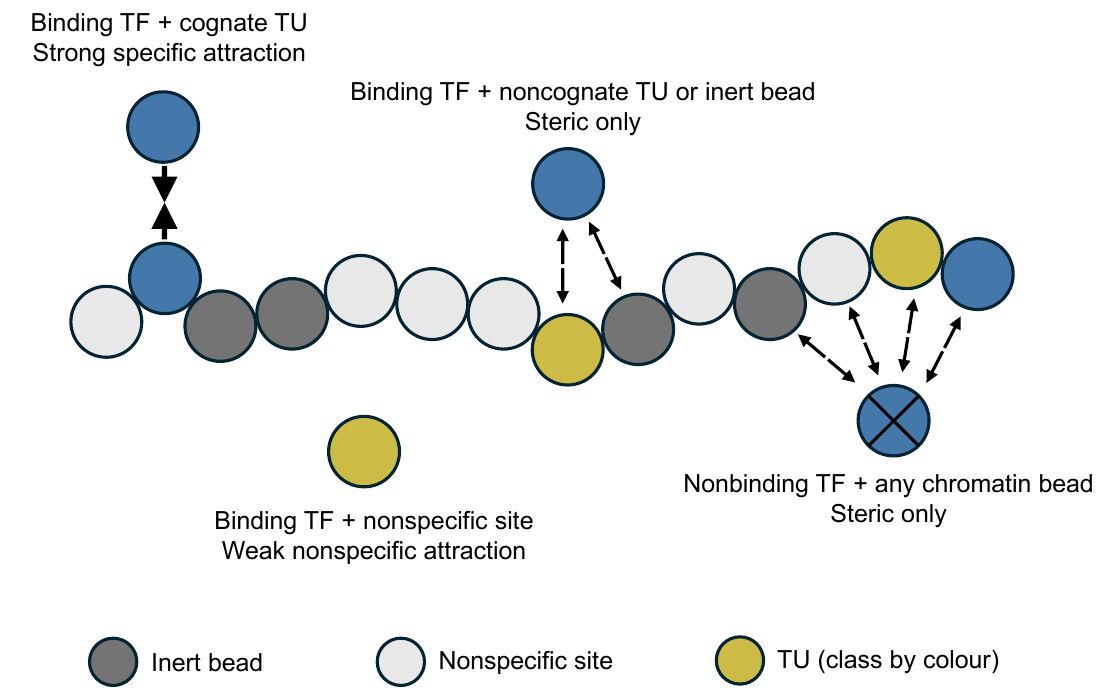}
    \caption{Schematic of the coarse-grained chromatin--TF model and its qualitative interaction rules. The chromatin polymer comprises inert beads (grey), nonspecific TF-binding sites (white), and transcription units (TUs; coloured according to their class). Binding TFs are strongly attracted to cognate TUs of the same class and weakly attracted to nonspecific sites. Their interactions with inert beads and noncognate TUs are purely steric. The crossed particle denotes a TF in the nonbinding state, which interacts sterically with all chromatin beads. Inward- and outward-pointing arrows indicate attractive interactions and steric repulsion, respectively. Thicker inward-pointing arrows denote stronger attraction. TF--TF interactions, which are not shown, are also purely steric.}
    \label{fig:schematic}
\end{figure}

The model comprises a single chromatin fibre, represented as a linear bead-and-spring polymer, and a population of transcription factors (TFs) diffusing in three dimensions.
Chromatin beads and TF particles are assigned the same effective diameter, $\sigma$, which defines the characteristic interaction length scale.
The assumption of a common diameter is made for simplicity, and does not imply that the two particle classes have comparable biological sizes.
Rather, it provides a minimal coarse-grained representation of steric interactions, TF--chromatin binding, and clustering.
% It was previously shown in~\cite{Semeraro2026} that accounting for differences in TF and chromatin bead size does not affect conclusions based on BIPS-mediated clustering.
Previous work has shown that conclusions regarding BIPS-mediated clustering are robust to differences in TF and chromatin bead size~\cite{Semeraro2026}.

The chromatin polymer is chemically heterogeneous and comprises three broad classes of beads: inert beads, nonspecific TF-binding sites, and transcription units (TUs; \fig{fig:schematic}). The TUs are further divided into five classes, indexed by $c\in\{1,\ldots,5\}$. In the simulation, inert and nonspecific chromatin beads are assigned particle types $11$ and $12$, respectively, while a TU of class $c$ is assigned type $12+c$.

The TF population similarly comprises five species, each associated with one TU class. A TF of species $c$ can occupy either a binding state, represented by particle type $2c-1$, or a nonbinding state, represented by type $2c$. This paired representation allows TFs to switch dynamically between binding and nonbinding states while retaining their species identity (see~\sctn{sec:tf_switching}). The complete particle-type mapping is summarised in \tbl{tab:particle_types}.

\begin{table}
    \centering
    \caption{Particle types in the coarse-grained chromatin--TF model. Here, $c\in\{1,\ldots,5\}$ denotes the TF or TU class.}
    \label{tab:particle_types}
    \renewcommand{\arraystretch}{1.1}
    \begin{tabularx}{\columnwidth}{@{}c l X@{}}
        \toprule
        Type & Particle & Role \\
        \midrule
        $2c-1$ & TF
            & Binding state of TF species $c$ \\
        $2c$ & TF
            & Nonbinding state of TF species $c$ \\
        $11$ & Chromatin
            & Inert polymer bead \\
        $12$ & Chromatin
            & Nonspecific TF-binding site \\
        $12+c$ & Chromatin
            & TU of class $c$ \\
        \bottomrule
    \end{tabularx}
\end{table}

Binding TFs interact weakly with nonspecific chromatin sites and strongly with TUs of the corresponding class, referred to as their cognate TUs (\fig{fig:schematic}, see also, e.g., ~\cite{Brackley2021}). Their interactions with inert beads and noncognate TUs are purely steric. Nonbinding TFs interact with all chromatin bead classes only through steric repulsion. Because a binding TF can contact multiple chromatin beads, it can bridge segments that are separated along the polymer contour but close in three-dimensional space. The resulting increase in local chromatin density promotes further TF recruitment, generating the positive feedback underlying BIPS~\cite{Brackley2016b,Brackley2017,Brackley2020,Ryu2021}. All TF--TF interactions are also purely steric, so TF clustering arises solely through chromatin-mediated bridging.

The motion of chromatin beads and TFs is governed by Langevin dynamics, described in \sctn{sec:langevin}. Polymer connectivity and rigidity are defined in \sctn{sec:bonded_interactions}, the nonbonded interactions in \sctn{sec:nonbonded_interactions}, and the TF switching dynamics in \sctn{sec:tf_switching}.

\subsection*{Langevin dynamics}
\phantomsection
\setrefname{Langevin dynamics}
\label{sec:langevin}

Each particle $i$, representing either a chromatin bead or a TF, obeys the Langevin equation
\begin{equation}
    m_i\ddot{\mathbf{r}}_i
    =
    -{\mathbf{\nabla}}_i U
    -\gamma\dot{\mathbf{r}}_i
    + \sqrt{2\gamma k_{\mathrm{B}}T} \boldsymbol{\eta}_i(t),
    \label{eq:langevin}
\end{equation}
where $m_i$ is the particle mass, $U$ is the total potential acting on the particle $i$, and $\gamma$ is the friction coefficient.
For chromatin beads, the conservative force $-\nabla_i U$ contains
contributions from polymer connectivity, bending rigidity and
nonbonded interactions. TFs experience only nonbonded pairwise interactions.

The term $\boldsymbol{\eta}_i(t)$ represents a zero-mean,
temporally uncorrelated stochastic noise.
Its amplitude is fixed by the fluctuation--dissipation relation,
coupling the system to a heat bath at temperature $T$.

 \begin{table*}[h]
    \centering
    \caption{Baseline model and dynamical parameters in reduced
    Lennard--Jones units.}
    \label{tab:model_parameters}
    \renewcommand{\arraystretch}{1.15}
    \begin{tabularx}{\textwidth}{@{}l c c X@{}}
        \toprule
        Quantity & Symbol & Value & Description \\
        \midrule

        \multicolumn{4}{@{}l}{\textit{Reduced units}} \\[2pt]
        
        Length scale
            & $\sigma$
            & $1.0$
            & Common particle diameter and unit of length. \\
        
        Energy scale
            & $\epsilon$
            & $1.0$
            & Reference energy used to define the reduced units. \\
        
        Mass scale
            & $m$
            & $1.0$
            & Common mass assigned to chromatin beads and TFs. \\
        
        Time scale
            & $\tau_{\mathrm{LJ}}$
            & $\sigma\sqrt{m/\epsilon}$
            & Characteristic Lennard--Jones time. \\
        
        \addlinespace
        \multicolumn{4}{@{}l}{\textit{Bonded polymer interactions}} \\[2pt]
        FENE stiffness
            & $k_{\text{FENE}}$
            & $30.0\,\epsilon/\sigma^2$
            & Stiffness of bonds connecting neighbouring chromatin beads. \\

        Maximum bond extension
            & $r_0$
            & $1.6\sigma$
            & Maximum extension permitted by the FENE potential. \\

        Bending stiffness
            & $k_{\mathrm{bend}}$
            & $3.0\,\epsilon$
            & Controls the local rigidity of the chromatin fibre. \\

        \addlinespace
        \multicolumn{4}{@{}l}{\textit{Nonbonded interactions}} \\[2pt]
        Steric interaction strength
            & $\epsilon_{\mathrm{rep}}$
            & $1.0\,\epsilon$
            & Repulsion between particle pairs with no
      attractive interaction.  \\
    
        Nonspecific binding strength
            & $\epsilon_{\mathrm{ns}}$
            & $3.0\,\epsilon$
            & Attraction between binding TFs and nonspecific chromatin sites. \\

        Specific binding strength
            & $\epsilon_{\mathrm{sp}}$
            & $8.0\,\epsilon$
            & Attraction between a TU and its cognate binding TF. \\

        Steric cutoff
            & $r_{\mathrm{rep}}$
            & $2^{1/6}\sigma$
            & LJ cutoff used for steric interactions. \\

        Binding cutoff
            & $r_{\mathrm{bind}}$
            & $1.8\sigma$
            & LJ cutoff used for attractive TF--chromatin interactions. \\

        \addlinespace
        \multicolumn{4}{@{}l}{\textit{Dynamics and TF switching}} \\[2pt]
        Temperature
            & $k_{\mathrm{B}}T$
            & $1.0\,\epsilon$
            & Thermal energy maintained by the Langevin thermostat. \\

        Friction coefficient
            & $\gamma$
            & $1.0\,m/\tau_{\mathrm{LJ}}$
            & Langevin friction coefficient. \\

        Integration timestep
            & $\Delta t$
            & $0.01\,\tau_{\mathrm{LJ}}$
            & Elementary Langevin integration timestep. \\

        Switching interval
            & $\Delta t_{\mathrm{sw}}$
            & $10^{4} \Delta t$
            & Interval between TF switching updates. \\

        Switching fraction
            & $f$
            & $0.01$
            & Fraction of each TF species switched at each update. \\
        \bottomrule
    \end{tabularx}
\end{table*}

\subsection*{Bonded polymer interactions}
\phantomsection
\setrefname{Bonded polymer interactions}
\label{sec:bonded_interactions}

Neighbouring chromatin beads are connected by a finitely extensible nonlinear elastic (FENE) bond potential~\cite{Grest1986,Kremer1990,Slater2009}
\begin{align}
    \label{eq:FENE}
    U_{\text{FENE}}(r_{jl}) = -\frac{k_\text{FENE}}{2} {r_0}^2 \ln\left(1 - \frac{r_{jl}^2}{{r_0}^2}\right),
\end{align}
where $k_\text{FENE}$ is the bond strength, $r_0$ the maximum bond length and $r_{jl} = \abs{ \vec{r}_j - \vec{r}_l }$ the distance between monomers $j$ and $l$, with $l = j - 1$ for bonded pairs.

The bending rigidity of the polymer backbone is modelled using a Kratky--Porod angle potential acting on successive triplets of chromatin beads $(i,i+1,i+2)$~\cite{pevsek2016mathematical},
\begin{align}
    \label{eq:Bending}
    U_{\text{bend}}(\theta_i)
    =
    k_{\text{bend}}\left(1+\cos\theta_i\right),
\end{align}
where $\theta_i$ is the internal angle at bead $i+1$, with $\theta_i=\pi$ corresponding to a straight chain, and $k_{\text{bend}}$ controls the bending stiffness.
The values of $k_{\mathrm{FENE}}$, $r_0$ and $k_{\mathrm{bend}}$ are summarised in \tbl{tab:model_parameters}.

\subsection*{Nonbonded interactions}
\phantomsection
\setrefname{Nonbonded interactions}
\label{sec:nonbonded_interactions}

Nonbonded interactions between particles are based on the
Lennard--Jones potential~\cite{Grest1986,Kremer1990,Slater2009}
\begin{align}
    \label{eq:LJ}
    U_{\mathrm{LJ}}(r_{jl})
    =
    4\epsilon_{jl}
    \left[
        \left(\frac{\sigma}{r_{jl}}\right)^{12}
        -
        \left(\frac{\sigma}{r_{jl}}\right)^6
    \right],
\end{align}
where $r_{jl}$ is the distance between particles $j$ and $l$, and $\epsilon_{jl}$ sets their interaction strength.
The potential has a repulsive core and an attractive well.
For purely steric pairs, we cut the potential at its minimum so that only the repulsive branch remains; for attractive pairs, we keep the full potential up to a larger cutoff.
In both cases, the interaction is truncated at a pair-dependent cutoff $r_{\mathrm{c},jl}$.

For purely steric interactions, the strength of interaction is set to $\epsilon_{jl}=\epsilon_{\mathrm{rep}}$. 
The cutoff is placed at the minimum of the Lennard--Jones potential, $r_{\mathrm{c},jl}=2^{1/6}\sigma$.
This potential applies between all pairs of chromatin beads and between all pairs of TFs.
It also applies between a binding TF and either an inert bead or a noncognate TU, and between a nonbinding TF and any chromatin bead.

For attractive TF--chromatin interactions, the cutoff is extended
beyond the minimum of the Lennard--Jones potential to
$r_{\mathrm{c},jl}=r_{\mathrm{bind}}>2^{1/6}\sigma$, thereby retaining
the attractive well.

A binding TF of species $c$ interacts weakly with every nonspecific
chromatin site, with interaction strength
\begin{align}
    \label{eq:nonspecific_strength}
    \epsilon_{(2c-1),12}
    =
    \epsilon_{\mathrm{ns}},
    \qquad
    c\in\{1,\ldots,5\}.
\end{align}
The same TF interacts strongly with TUs of the corresponding class,
\begin{align}
    \label{eq:specific_strength}
    \epsilon_{(2c-1),(12+c)}
    =
    \epsilon_{\mathrm{sp}},
    \qquad
    c\in\{1,\ldots,5\},
\end{align}
where $\epsilon_{\mathrm{sp}}>\epsilon_{\mathrm{ns}}$.
Both specific and nonspecific attractive interactions use the same
cutoff distance $r_{\mathrm{bind}}$.
The values of $\epsilon_{\mathrm{rep}}$, $\epsilon_{\mathrm{ns}}$, $\epsilon_{\mathrm{sp}}$ and
$r_{\mathrm{bind}}$ are summarised in \tbl{tab:model_parameters}.

We use reduced Lennard--Jones units based on the particle diameter
$\sigma$, the reference interaction energy $\epsilon$, and the particle mass $m$, setting $\sigma=\epsilon=m=1$.
The corresponding unit of time is $\tau_{\mathrm{LJ}}=\sigma\sqrt{m/\epsilon}$.
Particle positions and velocities are updated using the velocity--Verlet algorithm with a timestep $\Delta t=0.01\,\tau_{\mathrm{LJ}}$. A Langevin thermostat maintains the temperature at $k_{\mathrm{B}}T=\epsilon$, with a damping time $\tau_{\mathrm{damp}}=m/\gamma=\tau_{\mathrm{LJ}}$. All simulation parameters are summarised in \tbl{tab:model_parameters}.

These reduced units can be mapped to physical units as follows. First, one chromatin bead corresponds to $3$~kbp of chromatin, or $\sim 30$~nm~\cite{Brackley2016b,Rosa2008}. Second, the timescale is set by matching the Brownian time $\tau_{\rm B}=\sigma^2/D$ between simulations and experiments. Here, $D$ is the bead diffusion coefficient, given by the Einstein relation $D=k_{\mathrm{B}}T/\gamma$. With $\gamma=m/\tau_{\mathrm{LJ}}$ and $k_{\mathrm{B}}T=\epsilon$, this gives $\tau_{\rm B}=\tau_{\mathrm{LJ}}$. Assuming a nucleoplasm viscosity of $10$--$100$~cP~\cite{Michieletto2016}, one Brownian time, and hence one $\tau_{\mathrm{LJ}}$, corresponds to $\sim 0.6$--$6$~ms.

\subsection*{TF switching}
\phantomsection
\setrefname{TF switching}
\label{sec:tf_switching}

To prevent indefinite coarsening of TF clusters, TFs switch
stochastically between binding and nonbinding states~\cite{Brackley2017}.
For each TF species $c\in\{1,\ldots,5\}$, switching is implemented by
changing the particle type between $2c-1$ and $2c$, corresponding to
the binding and nonbinding states, respectively.
This changes only the interaction properties of the TF without altering its
position, species identity or the total number of TFs.

Switching is applied at discrete time intervals
$\Delta t_{\mathrm{sw}} = 10^4 \Delta t$.
At each update, a fraction $f = 0.01$ of the TFs belonging to each species is
selected at random and switched to the opposite state.
This procedure approximates a Poisson process with an effective
switching rate
$\alpha \simeq f/\Delta t_{\mathrm{sw}}$.

\begin{table*}[h]
    \centering
    \caption{Simulation setup, initial-relaxation, sampling, and ensemble
    parameters.}
    \label{tab:simulation_setup}
    \small
    \renewcommand{\arraystretch}{1.08}
    \begin{tabularx}{\textwidth}{@{}l c c X@{}}
        \toprule
        Quantity & Symbol & Value & Description \\
        \midrule

        \multicolumn{4}{@{}l}{\textit{System setup}} \\[2pt]
        Number of polymer beads
            & $N$
            & $6000$
            & Total number of beads in the chromatin polymer. \\

        Simulation-box dimensions
            & $L_x\times L_y\times L_z$
            & $100\sigma\times100\sigma\times100\sigma$
            & Periodic simulation box. \\

        TF population
            & $n_1,\ldots,n_{10}$
            & $40$ per type
            & Equivalent to $80$ particles per TF species when binding and
              nonbinding states are combined. \\

        Mean TU spacing
            & $\ell_{\mathrm{TU}}$
            & $30$ beads
            & Corresponds to a TU-assignment probability
              $p_{\mathrm{TU}}=1/30$. \\

        \addlinespace
    \addlinespace
    \multicolumn{4}{@{}l}{\textit{Initial relaxation}} \\[2pt]
    
    Relaxation duration
        & $t_{\mathrm{relax}}$
        & $50\,\tau_{\mathrm{LJ}}$
        & Duration of the initial relaxation under softened interactions. \\
    
    Soft-repulsion parameters
        & $(k_{\mathrm{soft}},r_{\mathrm{c}}^{\mathrm{soft}})$
        & $(100\,\epsilon,2^{1/6}\sigma)$
        & Prefactor and cutoff of the temporary soft potential. \\
    
    Harmonic-bond parameters
        & $(k_{\mathrm{h}},r_{\mathrm{h}})$
        & $(100\,\epsilon,1.1\sigma)$
        & Prefactor and equilibrium length of the temporary harmonic bonds. \\
    
    Relaxation bending stiffness
        & $k_{\mathrm{bend}}^{\mathrm{rel}}$
        & $10\,\epsilon$
        & Temporary stiffness of the Kratky--Porod bending potential. \\
    
    \addlinespace
    \multicolumn{4}{@{}l}{\textit{Production, sampling, and ensemble}} \\[2pt]
    
    Production duration
        & $t_{\mathrm{prod}}$
        & $10^5\,\tau_{\mathrm{LJ}}$
        & Duration of the production simulation. \\
    
    Saved-frame interval
        & $\Delta t_{\mathrm{save}}$
        & $10^{5}\Delta t$
        & Interval between consecutive saved configurations. \\
    
    Independent simulations
        & $N_{\mathrm{runs}}$
        & $50$
        & Runs initialised using independent configurations and random seeds. \\
        \bottomrule
    \end{tabularx}
\end{table*}

\subsection*{Initialisation and simulation ensemble}
\label{sec:initialisation}

For each simulation, a chromatin polymer of $N=6000$ beads is generated as a confined three-dimensional random walk within a cubic box of size $(100\sigma)^3$ with periodic boundary conditions. TF particles are distributed uniformly at random throughout the same volume. 
% The TF population is initially divided equally between the binding and
% nonbinding states of each species, with 40 particles in each state.
% This population was chosen to support BIPS-mediated clustering while retaining competition between TUs for a limited pool of TFs.
Unless otherwise stated, all results presented here were obtained using $80$ TFs per species in the initial state, with $40$ in the binding state and $40$ in the nonbinding state.
As shown in~\cite{Brackley2021}, this number of TFs places the system in a regime where clustering through BIPS is well established, %TF mediated bridging and clustering are well established, 
while competition between TUs for a limited pool of TFs remains important.
This competition introduces long-range correlations into the emerging transcriptional networks, giving rise to small-world organisation and polygenic or omnigenic regulation, consistent with experimental findings~\cite{Brackley2021,Boyle2017,Liu2019}.

TUs are assigned independently along the polymer with probability $p_{\mathrm{TU}}=1/30$ per bead, corresponding to a mean separation $\ell_{\mathrm{TU}}\simeq 30$ beads.
Each TU is then assigned one of the five classes with equal probability, thereby determining its cognate TF species. This TU density was chosen to avoid both an almost uniformly active polymer and an excessively sparse distribution of regulatory sites. Importantly, the same TU pattern is used in all conditions and all runs. This allows us to compare, for instance, the average transcriptional activity of a given TU in a given cell type across different simulations.

The randomly generated initial polymer configurations are first relaxed for
$5\times10^{3} \Delta t$, corresponding to
$50\,\tau_{\mathrm{LJ}}$, with a soft repulsive potential, to remove bead overlaps and sharp local bends.
%During this stage, the nonbonded interactions are replaced by the soft repulsive potential
%
%\begin{equation}
%    \label{eq:soft_relaxation}
%    U_{\mathrm{soft}}(r_{jl})
%    =
%    \begin{cases}
%        k_{\mathrm{soft}}
%        \left[
%            1+\cos\left(\dfrac{\pi r_{jl}}{r^{\mathrm{soft}}_{\mathrm{c}}}\right)
%        \right],
%        & r_{jl}<r_{\mathrm{c}}, \\[2mm]
%        0,
%        & r_{jl}\geq r_{\mathrm{c}},
%    \end{cases}
%\end{equation}
%
%where $k_{\mathrm{soft}} = 100 \epsilon$ and ${r^{\mathrm{soft}}_{\mathrm{c}}}=2^{1/6}\sigma$.
During this stage, neighbouring chromatin beads are connected by harmonic springs.
%
%\begin{align}
%    \label{eq:harmonic_relaxation}
%    U_{\mathrm{h}}(r_{jl})
%    =
%    k_{\mathrm{h}}
%    \left(
%        \frac{r_{jl}-r_{\mathrm{h}}}{\sigma}
%    \right)^2,
%\end{align}
%
%with $k_{\mathrm{h}} = 100 \epsilon$ and $r_{\mathrm{h}} = 1.1 \sigma$. 
The same Kratky--Porod bending potential given by
\eq{eq:Bending} is retained during relaxation, but its stiffness is temporarily increased from $k_{\mathrm{bend}}=3\epsilon$ to $k_{\mathrm{bend}}^{\mathrm{rel}}=10\epsilon$.
Following this relaxation stage, the production potentials are restored by replacing the harmonic bonds with FENE bonds, setting the bending stiffness to its production value, and activating the complete matrix of steric, nonspecific and specific interactions.

Because the model is stochastic, observables are calculated from an ensemble of $N_{\mathrm{runs}}=50$ independent simulations generated
using distinct initial configurations and random seeds.
The parameters governing system setup, initial relaxation, sampling,
and ensemble size are summarised in
\tbl{tab:simulation_setup}.

\subsection*{Differentiation protocols}
\label{sec:differentiation_protocols}

We model changes in cell state through two idealised modifications of the chromatin--TF system.
The two differentiation protocols independently reduce either chromatin accessibility or TF diversity, allowing their effects on transcriptional
dynamics to be distinguished.
These protocols define idealised dynamical regimes rather than models
of specific cell types and are summarised schematically in \fig{fig:protocol}.

As differentiation is initiated before the stem-like chromatin--TF system has fully equilibrated, the early stage of our protocol effectively mimics moving briefly up and then down a developmental landscape, similar to Waddington's landscape~\cite{Wang2011,Mojtahedi2016}. Biologically, this mirrors the behaviour of rapidly dividing stem and progenitor cells, where frequent mitoses reset three-dimensional chromatin folding and keep the genome in a globally accessible, non-equilibrated state~\cite{Mizi2020,Ma2025,Pauklin2013}. Starting from a non-equilibrated initial configuration is therefore a choice of our minimal toy model. Note that initialising from a fully equilibrated stem-like state would be expected to yield qualitatively similar late-time results; however, the early-time transient dynamics would change.

\begin{table*}[h]
    \centering
    \caption{Model transformations and parameters used in the
    differentiation protocols.}
    \label{tab:protocol_parameters}
    \small
    \renewcommand{\arraystretch}{1.12}
    \begin{tabularx}{\textwidth}{
        @{}
        >{\raggedright\arraybackslash}p{0.18\textwidth}
        >{\raggedright\arraybackslash}p{0.15\textwidth}
        >{\raggedright\arraybackslash}p{0.15\textwidth}
        >{\raggedright\arraybackslash}p{0.15\textwidth}
        X
        @{}
    }
        \toprule
        Protocol
        & Model feature
        & Reference state
        & Transformed state
        & Implementation \\
        \midrule

        Chromatin-based protocols
            & Regional chromatin labelling
            & Stem-like chromatin
            & Alternating A/B-labelled chromatin (types unchanged)
            & Beads are labelled by contour position in blocks of
      $P_A=200$ A beads followed by $P_B=200$ B beads, giving $P=400$. \\

        Reduced chromatin accessibility
            & B-region bead identity
            & Nonspecific type 12
            & Inert type 11
            & Non-TU beads in B regions are converted to type 11;
              TUs remain unchanged. \\

        Reduced TF diversity
            & TF-species diversity
            & Five species
            & Two species
            & Species-3 TFs are reassigned to species 1 and species-4--5 TFs
            to species 2; binding states remain unchanged. \\

        Gradual accessibility reduction
            & Chromatin conversion rate
            & Zero
            & $\simeq5$ beads per update
            & Eligible type-12 beads in B regions are converted to
              type 11 every $10^{4}\Delta t$. \\

        Gradual TF-diversity reduction
            & TF conversion fraction
            & $f_{\mathrm{col}}=0$
            & $f_{\mathrm{col}}=0.002$
            & A fraction $f_{\mathrm{col}}$ of the remaining species-3--5 TFs
            is reassigned to species 1 or 2 every $10^{4}\Delta t$. \\

        \bottomrule
    \end{tabularx}
\end{table*}

\subsubsection*{Reduced chromatin accessibility}
\label{sec:chromatin_differentiation}

In the first protocol, we model differentiation through reduced chromatin accessibility, which is implemented by rendering the non-TU chromatin within selected regions inert to TF binding. This protocol is motivated by biological observations that differentiated cells are rich in inert heterochromatin with respect to stem cells~\cite{Meshorer2006,FaroTrindade2006}.

Within inert chromatin regions, non-TU beads are converted from nonspecific
binding sites (type 12) to inert beads (type 11).
Inert beads no longer attract TFs and interact with them only
sterically, but retain polymer connectivity and excluded-volume
interactions.
TU beads remain unchanged, including those within inert regions, and
therefore preserve their cognate TF-binding interactions.

To apply this along the polymer, we divide it into repeating blocks of
$P$ beads.
Each block comprises an A region of length $P_A$, in which
non-TU beads remain type 12, followed by a B region of
length $P_B=P-P_A$, in which they are converted to type 11.
We use $P=400$ and $P_A=P_B=200$, producing alternating regions of
higher and lower TF accessibility along the polymer contour
(\tbl{tab:protocol_parameters}).
The protocol therefore alters the chromatin environment surrounding the
TUs while leaving the TUs themselves unchanged.

\subsubsection*{Reduced TF diversity}
\label{sec:tf_diversity}

A complementary differentiation protocol reduces the diversity of the
TF population while leaving the chromatin bead identities and
interaction sites unchanged. This protocol is motivated by the biological observation that stem cells express a broader repertoire of transcription factors than differentiated cells~\cite{Graf2009,Lambert2018}.

In this second protocol, TFs belonging to species 3, 4 and 5 are reassigned to species 1 and 2,
such that the original five TF species are reduced to two.
Specifically, species 3 is converted to species 1, while species 4 and
5 are converted to species 2.

The binding state of each TF is preserved during reassignment.
The corresponding particle-type mapping is therefore
\begin{align}
    5 \rightarrow 1, \, \, \,
    6 \rightarrow 2, \, \, \,
    7 \rightarrow 3, \, \, \,
    8 \rightarrow 4, \, \, \, 
    9 \rightarrow 3, \, \, \, 
    10 \rightarrow 4.
    \label{eq:tf_collapse}
\end{align}
This transformation preserves the total number of TF particles while reducing the number of distinct TF species capable of binding to the chromatin (\tbl{tab:protocol_parameters}).

\begin{figure}
    \centering
    \includegraphics[width=\linewidth]{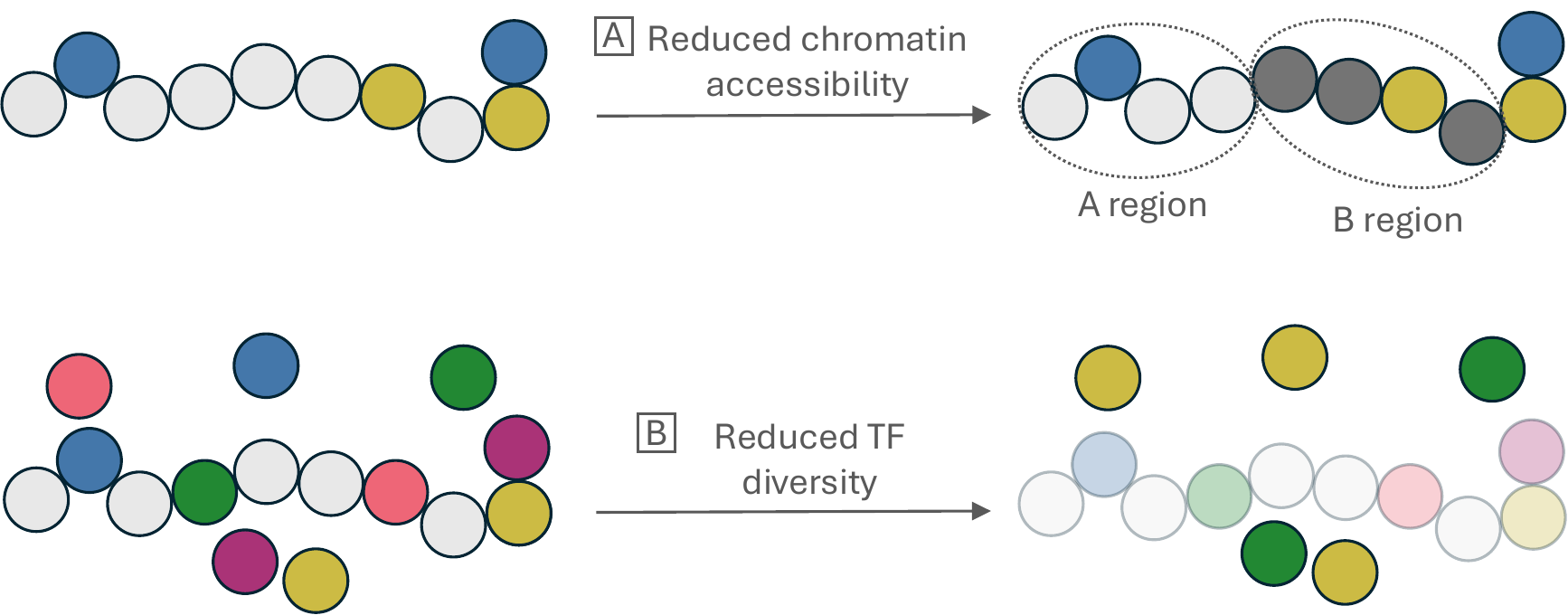}
    \caption{
    Schematic of the model transformations used to represent
    differentiation.
    In each panel, the left shows the initial chromatin and TFs, and the right shows the same system after the transformation.
    Chromatin comprises nonspecific binding sites (white) and
    transcription units (TUs; coloured), while free coloured particles
    denote TFs.
    Matching colours identify cognate TU--TF classes.
    For clarity, only representative polymer segments and a subset of
    TU--TF classes are shown.
    (A) Reduced chromatin accessibility: non-TU type-12 beads in B
    regions are converted to inert type-11 beads (grey), while A-region
    beads and all TUs remain unchanged.
    (B) Reduced TF diversity: TFs are reassigned from five species to two, while the chromatin remains unchanged.
    The chromatin is faded only to highlight the TF reassignment.
    }
    \label{fig:protocol}
\end{figure}

\subsubsection*{Gradual progression}
\label{sec:gradual_progression}

The protocols above (\fig{fig:protocol}) define the endpoint of each cell-state
transformation.
To represent transitions towards these endpoints as dynamical processes rather than instantaneous switches, bead identities are reassigned incrementally during the simulation.

For the reduced-accessibility protocol, particle types are updated every
$10^{4}\Delta t$.
At each update, approximately five eligible type-12 beads are selected
at random from the B regions and converted to inert type-11 beads.
TU beads remain unchanged throughout this process.
Repeated updates progressively reduce the fraction of accessible
background chromatin within the B regions.

For the reduced-TF-diversity protocol, the chromatin polymer remains
unchanged.
At each update, a fraction $f_{\mathrm{col}}=0.002$ of the remaining
TFs belonging to species 3--5 is selected at random and reassigned
according to the mapping in \textbf{Map \ref{eq:tf_collapse}}.
Binding and nonbinding TFs are mapped separately, preserving their switching state during the conversion.
Repeated updates therefore reduce TF diversity continuously until only
species 1 and 2 remain.

\section*{Results}

Having established the chromatin model and the two differentiation protocols, we now ask how transcription changes during differentiation.
We first track changes in TU activity patterns. 
We assess variation in activity both amongst different TUs within a single chromatin fibre and, for each TU, across  independent chromatin fibres.
We then examine how individual TUs transition between active and inactive states. Finally, we ask how these transcriptional changes relate to the three-dimensional organisation of chromatin.

\subsection*{Differentiation increases transcriptional selectivity and transiently amplifies cell-to-cell variability}

The activity of each TU was represented as a binary trace. A TU was considered active when at least one binding-competent TF of the same colour was within the transcriptional interaction distance, and inactive otherwise~\cite{Brackley2021,Chiang2025}.
Each trace was analysed in two-frame windows, shifting the window by one frame at a time.
Within each window, the activity of $\mathrm{TU}_i$, \(p_i(t)\), was the fraction of frames in which it was active.
Here, $t$ denotes the time at the centre of the window.
Unless stated otherwise, all activities and quantities derived from them use this two-frame window.
The activities of participating TUs -- those active at least once during the analysed interval -- were assembled into the vector $\mathbf{p}(t)$.
We refer to this vector as the ``transcriptional programme''.

\begin{figure*}
    \centering
    \includegraphics[width=\textwidth]{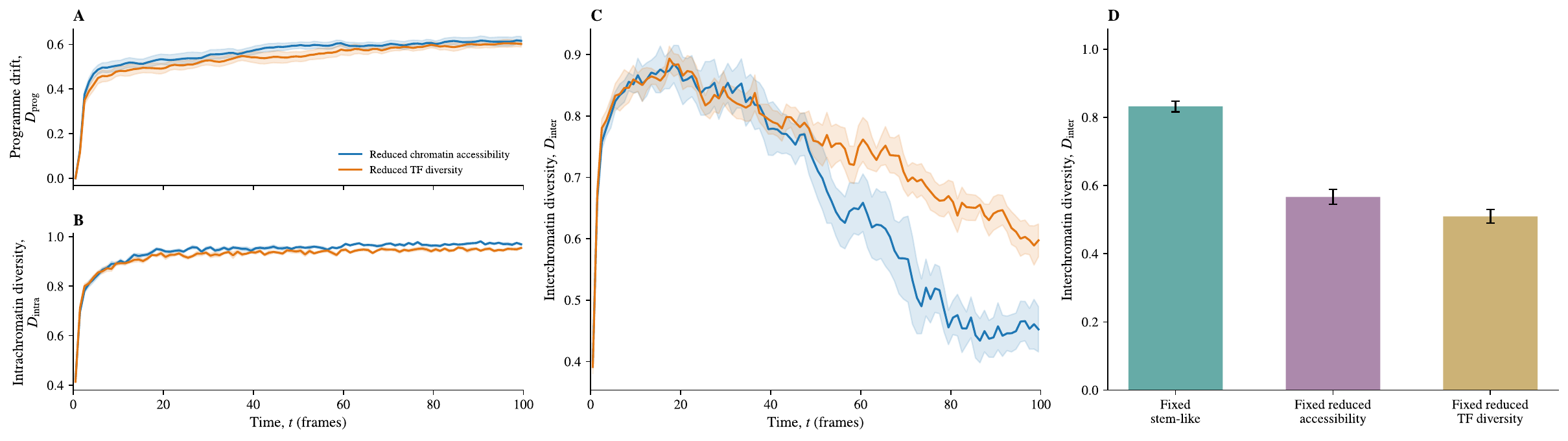}
    \caption{
    \textbf{Transcriptional programme drift and diversity in differentiating and fixed conditions.}
    Differentiating simulations compare reducing chromatin accessibility (blue)
    with reducing TF diversity (orange).
    \textbf{(A)} Programme drift, $D_{\mathrm{prog}}$, measured as the
    cosine distance between the window-averaged TU activity vector and its initial reference.
    \textbf{(B)} Intrachromatin diversity, $D_{\mathrm{intra}}$,
    quantifying the normalised variance of TU activities within
    each chromatin realisation.
    \textbf{(C)} Interchromatin diversity, $D_{\mathrm{inter}}$,
    quantifying the normalised variance of each TU's activity
    across independent realisations, averaged over TUs.
    \textbf{(D)} Interchromatin diversity in the fixed stem-like and fixed differentiated conditions
    (the latter for both reduced-accessibility and reduced-TF-diversity protocols),
    averaged over the analysed time windows.
    %Interchromatin comparisons use TUs recorded in every realisation
    %within each condition and active at least once across those realisations.
    Lines in A and B show means across realisations, with shaded
    regions indicating one SEM. Shading in C and error bars in D
    indicate delete-one-realisation jackknife standard errors.}
    \label{fig:Fig3}
\end{figure*}

To quantify how the transcriptional programme changes over time, we took the activity vector in the first time window of each simulation, $\mathbf{p}_0$, as the reference.
We then defined the programme drift as
\begin{equation}
    \label{eq:drift}
    D_{\mathrm{prog}}(t) =
    1-
    \frac{\mathbf{p}(t)\cdot\mathbf{p}_0}
    {\lVert\mathbf{p}(t)\rVert\lVert\mathbf{p}_0\rVert},
\end{equation}
i.e. one minus the cosine similarity between the two activity patterns.
It is zero when the pattern of TU activities remains unchanged, increases as that pattern diverges from the reference, and is insensitive to uniform rescaling of $\mathbf{p}(t)$.

Both differentiation protocols showed a similar increase in programme drift, with a sharp initial rise followed by a more gradual increase (\fig{fig:Fig3}A). This indicates that the TU activity pattern progressively differed from its initial state.
% Whether the resulting patterns persist requires a separate analysis.

Whilst programme drift measures changes in the activity pattern across participating TUs, 
we next asked whether differentiation also produces a stronger separation between TUs with high and low activity within the same chromatin fibre. This would be expected when a cell differentiates as some genes are turned on and others off~\cite{Mizi2020}.
To address this, we calculated the intrachromatin diversity, \(D_{\mathrm{intra}}(t)\).
Within each chromatin realisation, this quantity measures the variance of \(p_i(t)\) across participating TUs, normalised by the Bernoulli variance at their mean activity,
\begin{equation}
    \label{eq:intrachromatin_diversity}
    D_{\mathrm{intra}}(t)
    =
    \frac{\operatorname{Var}_{i}[p_i(t)]}
    {\bar{p}(t)\,[1-\bar{p}(t)]},
\end{equation}
where $\bar{p}(t)$ is the mean activity across participating TUs in the same time window.
The normalisation expresses the observed variance in TU activity as a fraction of its upper bound at the same mean activity.
%A low value indicates that TUs have relatively similar activities, whereas 
Intrachromatin diversity increased strongly under both differentiation protocols (\fig{fig:Fig3}B), indicating that activity became more unevenly distributed among TUs within the same chromatin fibre. %with some TUs are active more frequently than others within the sampled window.
%Reduced accessibility produced slightly higher late-time intrachromatin diversity than reducing TF diversity, despite similar programme drifts.

%As the separation between high- and low-activity TUs increased within each chromatin realisation, 
To see whether the same or different sets of TUs were selected for activation and silencing in different realisations, we next asked whether a given TU showed similar activity levels across independent chromatin fibres.
To address this question, we calculated the interchromatin diversity, \(D_{\mathrm{inter}}(t)\).
For each TU, we measured the variance of its activity across independent realisations within the same time window, and again normalised it by the Bernoulli variance at its mean activity across those realisations.
These normalised variances were then averaged over TUs recorded in every realisation of the same condition. %and active at least once across those realisations. 
A recorded TU that was silent in a given realisation contributed zero activity for that realisation.
Interchromatin diversity can therefore be viewed as a measure of cell-to-cell transcriptional variability~\cite{Kaern2005,Chiang2025}.

Interchromatin diversity showed a nonmonotonic response under both protocols (\fig{fig:Fig3}C). %Its initial increase indicates that independent realisations developed increasingly different TU activity patterns. 
Importantly, corresponding TU activities became more similar across realisations after an initial increase in diversity, with a more pronounced reduction under reduced accessibility. 
The final diversity remained above its initial value under both protocols. Note that this does not show that differentiation failed to reduce diversity; the initial value is not a stem-like reference, since differentiation began before TU activity patterns had time to develop.

We therefore asked whether variability in TU activity across realisations was lower or higher in the differentiated conditions than in the stem-like condition. To test this, we ran separate simulations in which we maintained one of three conditions throughout each run: stem-like state, reduced chromatin accessibility or reduced TF diversity (\fig{fig:Fig3}D).  
Chromatin binding properties and TF species composition were fixed, while chromatin and TFs remained mobile and TFs continued to switch between binding and nonbinding states.

Time-averaged interchromatin diversity was lower in both fixed differentiated conditions, reduced accessibility and reduced TF diversity, than in the fixed stem-like condition (\fig{fig:Fig3}D). This is in line with biological evidence from scRNA-seq experiments that transcriptional variability is higher in stem cells than in differentiated ones~\cite{Ma2025}.
%Note that the two differentiated conditions ranked differently in the two settings. In the fixed simulations, reduced TF diversity gave the lowest time-averaged diversity. In the differentiation simulations, reduced accessibility gave the lowest diversity towards the end (\fig{fig:Fig3}C).

\begin{figure*}
    \centering
    \includegraphics[width=\linewidth]{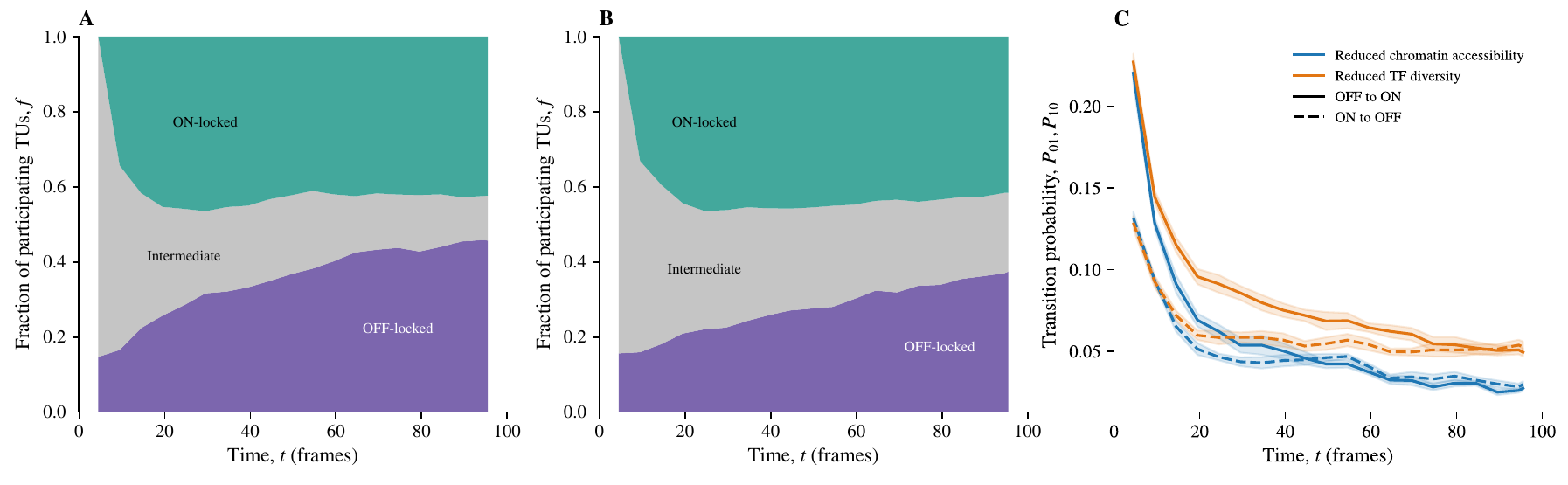}
    \caption{
    \textbf{Transcriptional commitment during reductions in chromatin accessibility and TF diversity.}
    \textbf{(A,B)} Fractions of participating TUs classified as
    OFF-locked ($p_i<0.05$), intermediate ($0.05\leq p_i\leq0.95$), or ON-locked ($p_i>0.95$)
    under the reduced-accessibility protocol (A) and the
    reduced-TF-diversity protocol (B).
    Fractions were calculated in 10-frame windows (rather than the default two-frame windows, for which $p_i$ can only take the values 0, 0.5 and 1) and averaged across independent realisations.
    \textbf{(C)} Probability of transitioning from OFF to ON ($P_{01}$, solid) or from ON to OFF ($P_{10}$, dashed) between successive saved frames. Blue denotes reducing chromatin accessibility and orange
    denotes reducing TF diversity.
    Lines show means across independent realisations and shading indicates one SEM.
    }
    \label{fig:Fig4}
\end{figure*}

Similar activity across realisations does not equate to stable activity over time. Indeed, programme drift kept increasing over the same period (\fig{fig:Fig3}A). 
In the following, we therefore investigate whether the programme within each realisation persists.

% Together, these results show that the transcriptional programme changes during differentiation and that activity becomes more selective within each chromatin fibre. Activity patterns first diverge across realisations and then become more similar.
% But being similar across realisations does not mean being stable in time.
% Indeed, programme drift kept increasing over the same period (\fig{fig:Fig3}A). 
% We therefore next asked whether the transcriptional programme within each realisation persists over time.

% \subsection*{Commitment emerges through the progressive suppression of transcriptional switching}
\subsection*{Commitment emerges through the progressive suppression of transitions between transcriptional states}

% We next examined how the locked populations emerge through time and which changes in the underlying switching dynamics accompany their formation.
For the transcriptional programme to be stable over time, we expect some TUs to stay in the same state, either ON or OFF. We call these TUs ``locked''. To find them, we classified each TU by its mean activity $p_i(t)$ over the 10-frame window: OFF-locked when $p_i(t)<0.05$, ON-locked when $p_i(t)>0.95$, and intermediate otherwise.
%``Locked'' therefore means persistence within this window, not permanent commitment.
We then followed the fractions of ON-locked, OFF-locked and intermediate TUs over time, calculated for each simulation and averaged across independent realisations.

Under reduced accessibility, the ON-locked fraction rose sharply at first and then plateaued, while the OFF-locked fraction kept rising; concomitantly, the intermediate fraction kept falling (\fig{fig:Fig4}A).
Reduced TF diversity gave a qualitatively similar pattern %, but more TUs stayed intermediate and fewer became OFF-locked 
(\fig{fig:Fig4}B). %The ON-locked fractions were similar in the two protocols.
TUs therefore separated (or ``committed'') into mostly ON and mostly OFF groups, more strongly under reduced accessibility.
The fractions changed the fastest early on and more slowly later.

%However, slowly changing fractions do not show that the same TUs stay in the same category across successive windows: the totals can stay stable while the membership keeps changing.
To identify the origin of the commitment, we measured the probabilities of transitioning between the inactive and active states, $P_{01}$ (OFF to ON) and $P_{10}$ (ON to OFF) (\fig{fig:Fig4}C). Within each sliding window, we considered all consecutive pairs of frames.
The OFF to ON probability $P_{01}$ is the number of $0\rightarrow1$ transitions divided by the number of frame pairs beginning in the OFF state, and $P_{10}$ is the number of $1\rightarrow0$ transitions divided by the number of frame pairs beginning in the ON state.
Transitions were pooled across participating TUs within each simulation, and the probabilities were then averaged across independent realisations.
We found that both probabilities declined over time under both protocols (\fig{fig:Fig4}C). In other words, fewer TUs changed state as the locked populations grew.
% $P_{01}$ started higher and fell more, and within each protocol the two probabilities reached similar values at late times.
% Late in the run, leaving the OFF state was therefore about as unlikely as leaving the ON state.
At late times, both probabilities were higher under reduced TF diversity, so more TUs kept visiting both states, which matches its larger intermediate fraction.
%The origin of this difference is not established by these measurements.
One possible reason for this difference is that nonspecific sites, which remain under reduced TF diversity but not under reduced accessibility, keep recruiting TFs and so sustain transitions between OFF and ON states. Testing this would require relating TU transitions to their local TF environment.

To understand where the decline in reactivation probability originated, %fewer new ON episodes, 
we compared two equally long windows, frames 0--19 and 81--100, using the same participating TUs within each realisation.
Late in differentiation, the mean number of consecutive frame pairs beginning in the OFF state increased from $1778.9 \pm 29.5$ to $1898.1 \pm 22.0$ under reduced accessibility, and from $1753.1 \pm 18.6$ to $1830.2 \pm 31.1$ under reduced TF diversity.
Despite this, the number of OFF-to-ON transitions decreased from $287.8 \pm 4.4$ to $51.5 \pm 2.3$ and from $311.6 \pm 4.4$ to $93.0 \pm 4.0$, respectively, reductions of approximately $82\%$ and $70\%$ (calculated from the early and late ensemble means).
% Normalising by the number of participating TUs and sampled frame intervals gave an ON-episode initiation frequency of $0.0788 \pm 0.0013$ early and $0.0141 \pm 0.0006$ late under reduced accessibility, compared with $0.0833 \pm 0.0011$ and $0.0249 \pm 0.0011$ under reduced TF diversity. \zv{leaving this out because it gives exactly the same numbers.}
Fewer new ON episodes therefore began late in differentiation although there were more opportunities for reactivation, suggesting a reduction in effective burst initiation.

% This provides a kinetic explanation for the accumulation of locked TUs. Early in differentiation, switching remains sufficiently frequent for TUs to move between transcriptional states. As differentiation proceeds, reactivation becomes increasingly rare, favouring persistence in the OFF state. At the same time, the reduction in ON to OFF switching favours persistence in the active state. Together, these changes are consistent with the depletion of the intermediate population and the accumulation of TUs observed in one state throughout the window.\zv{was repetetive}
This gives a kinetic account of how locked TUs accumulate. As differentiation proceeds, reactivation becomes rarer, which favours persistence in the OFF state. The ON to OFF transition probability also declines, which favours persistence in the ON state.
TUs therefore more often stay in one state throughout the window, and the intermediate population is depleted. We refer to this phenomenon as ``transcriptional fossilisation''. %, a regime where 
%Fossilisation is not simply more inactive TUs, or a uniform shutdown of transcription. Instead, 
%both active and inactive TUs become more persistent.

% Transcriptional fossilisation can therefore be understood as a loss of switching between ON and OFF states within the sampled windows.
 %The particularly strong suppression of OFF to ON switching under reduced accessibility is consistent with its more sharply divided activity distribution.
%These measurements, however, do not show whether the same TUs stay active or inactive over longer times, which requires a direct measure of within-run temporal persistence.

% % Figures 3 and 4 together establish a coherent transcriptional progression.
% Figures 3 and 4 together show a progression.
% Both protocols move the system away from its initial programme.
% % Independent realisations first diverge, and are then accompanied by a depletion of intermediate TU activities, an increase in the locked fractions, and a decline in switching probabilities.
% Independent realisations first diverge, and then intermediate TU activities are depleted, the locked fractions grow and switching probabilities fall.
% % These observations support a progressive restriction of transcriptional switching.
% These measurements do not show whether the same TUs stay active or inactive over longer times, which requires a direct measure of within-run temporal persistence.

Having characterised how TU transitions between ON and OFF are restricted, we next asked whether this fossilisation is accompanied by a change in the three-dimensional organisation of chromatin and TFs.

\begin{figure*}
    \centering
    \includegraphics[width=\textwidth]{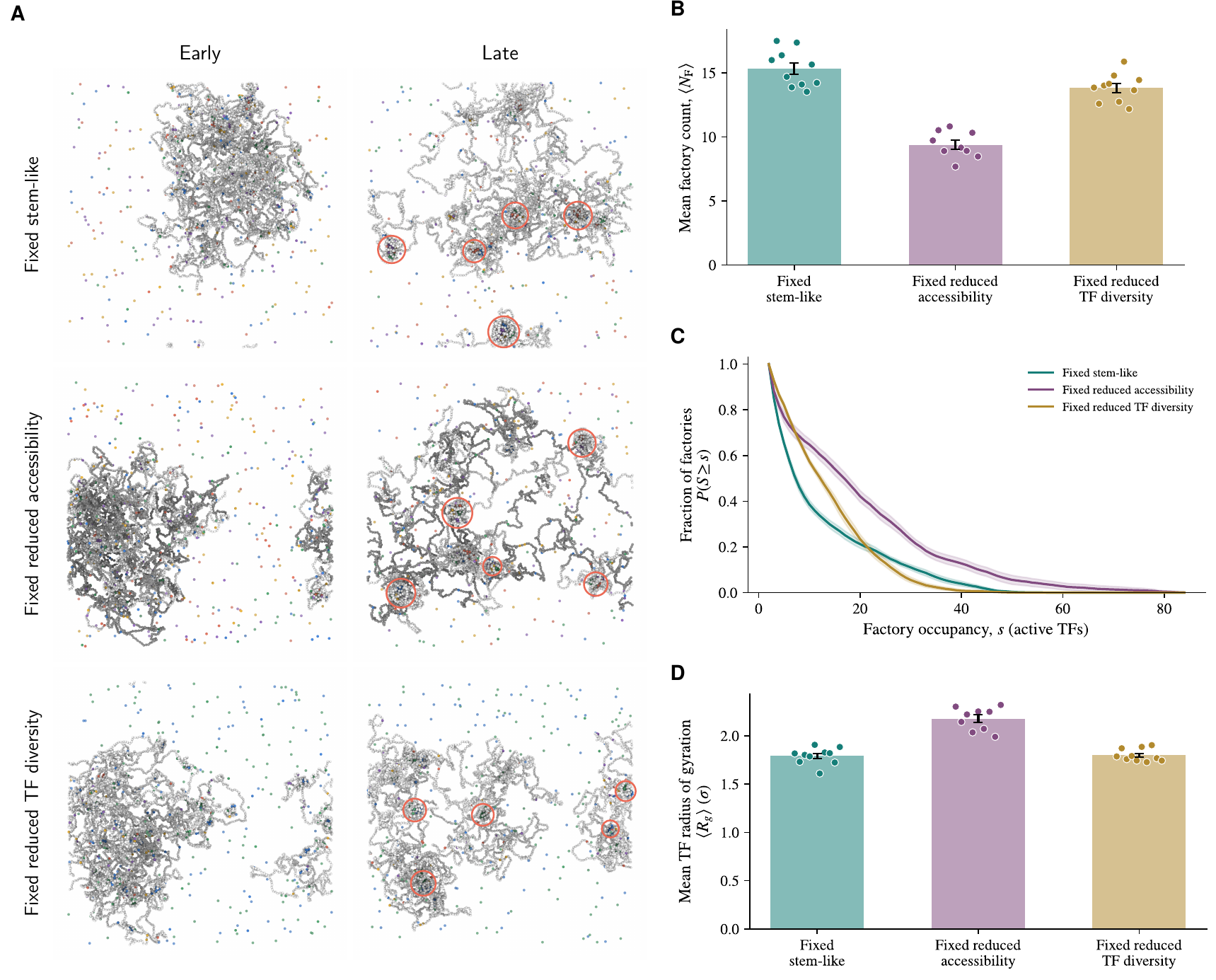}
    \caption{
    \textbf{Factory formation and organisation in fixed conditions.}
    \textbf{(A)} Representative early and late configurations in the fixed stem-like, fixed reduced-accessibility and fixed reduced-TF-diversity conditions.
    Nonspecific chromatin beads are shown in light grey, while inert chromatin beads (present only in the reduced-accessibility condition) are shown in darker grey. The five TU classes and their corresponding TF species are distinguished by colour (blue, green, gold, coral and purple). Binding TFs are shown at full opacity, while nonbinding TFs are shown with reduced opacity. Red circles highlight selected factories in the late configurations. \textbf{(B)} Mean number of factories, $\langle N_{\mathrm{F}}\rangle$. \textbf{(C)} Complementary cumulative distribution of factory occupancy, $P(S\geq s)$, giving the fraction of factories containing at least $s$ active TFs. \textbf{(D)} Mean radius of gyration of the active TFs within factories, $\langle R_g\rangle$, in units of the bead diameter, $\sigma$.
    Factories were unwrapped across periodic boundaries before calculating $R_g$.
    Panels B--D compare the fixed stem-like, fixed reduced-accessibility and fixed reduced-TF-diversity conditions. Factory identification follows the definition in the text, with a minimum occupancy of two active TFs and at least one TU. Statistics use frames 0--100 from trajectories reaching frame 100. In B and D, points represent individual run averages; bars show their mean and error bars the standard error of the mean. In C, occupancy distributions are calculated from factory observations pooled over time within each run; the line and shading show the mean and standard error across runs.}
    \label{fig:factory_organisation}
\end{figure*}

\subsection*{Transcriptional commitment is accompanied by distinct patterns of factory organisation}

BIPS and the formation of TF (and TU) clusters provide a link between transcriptional dynamics and chromatin organisation~\cite{Brackley2021}. An active TF binds strongly to a TU of the same colour and weakly to nonspecific attractive sites.
Each TF is multivalent and can contact several chromatin sites at once, %and each bead can contact several TFs, 
resulting in the formation of connected networks of TFs and chromatin, reminiscent of transcription factories~\cite{Brackley2016b}.
We therefore asked how factory organisation differed between the fixed conditions, and how TU contacts and factory occupancy evolved during differentiation.

For each frame, we built a graph with active TFs and chromatin binding sites as nodes.
An edge connected an active TF to an allowed binding site when their separation was less than $r_{\mathrm{bind}}$; TF--TF contacts and covalent bonds along the backbone were excluded.
We defined a transcription factory as a connected component containing at least two active TFs and at least one TU.
Note that active TFs in a factory did not all need to contact the same TU directly; they could be connected through other TF--chromatin contacts.
% Include the supporting analyses in the SI before restoring the statement
% that thresholds of five or ten active TFs yield the same qualitative behaviour.

We first inspected representative snapshots of the fixed conditions (\fig{fig:factory_organisation}A).
In these snapshots, spatially distinct assemblies form between early and late times, even when chromatin accessibility and TF diversity are held fixed.
%Next, we quantified factory organisation in all three conditions.
Whilst all three fixed conditions contained factories, reduced accessibility had fewer factories on average than the fixed stem-like condition, whereas reduced TF diversity stayed closer to the stem-like value (\fig{fig:factory_organisation}B).
%These averages cover frames 0--100, including early factory assembly.
The reduced accessibility results are in line with experiments showing that differentiation results in a decline in the number of transcription factories due to the decrease in the fraction of active chromatin~\cite{FaroTrindade2006}.

We also measured how active TFs were distributed among factories, using the factory occupancy $S$, the number of active TFs per factory (\fig{fig:factory_organisation}C). Reduced accessibility gave a larger share of highly occupied factories than either other condition.
Reduced TF diversity also changed the distribution with respect to stem-like conditions, %but its curve crossed the stem-like curve, so 
but it did not shift occupancy uniformly up or down. 

Finally, we measured the spatial extent of each factory (\fig{fig:factory_organisation}D). We defined it as the radius of gyration $R_g$ of its active TFs, the root-mean-square distance of the TFs from their centre of mass.
The mean $R_g$ was modestly greater under reduced accessibility, whereas reduced TF diversity stayed close to the stem-like value.
Reduced accessibility was therefore associated with fewer, more highly occupied factories of somewhat larger extent, while reduced TF diversity changed occupancy without a comparable change in radius. These results fit within experimental measurements which normally show similar factory size within stem and differentiated cells~\cite{FaroTrindade2006}, with some evidence for larger occasional factories in the latter~\cite{Eskiw2011}. 

\begin{figure*}
    \centering
    \includegraphics[width=\linewidth]{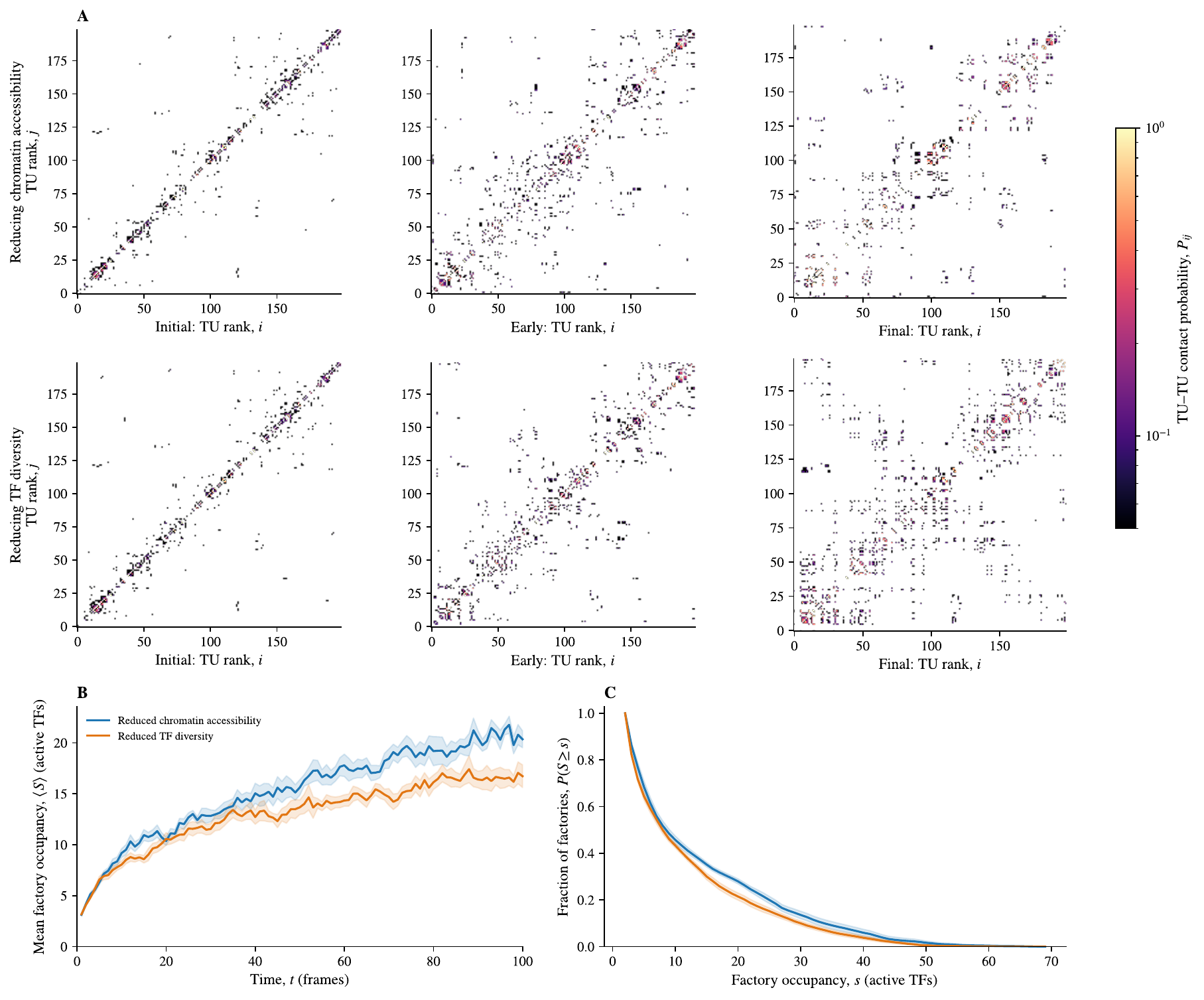}
    \caption{
    \textbf{Evolution of TU contacts and factory occupancy during differentiation.}
    \textbf{(A)} TU--TU contact probability maps for reducing
    chromatin accessibility (top) and reducing TF diversity
    (bottom), shown at initial, early and final stages.
    TUs are ordered by their position along the polymer.
    A contact is recorded when the TU separation is less than
    $1.8\sigma$, accounting for periodic boundaries.
    Maps are averaged over independent runs and over frames
    0--1, 10--11 and 99--100, respectively, and share a
    logarithmic colour scale.
    \textbf{(B)} Mean factory occupancy,
    $\langle S\rangle$, measured as the number of active TFs
    per factory at each saved frame.
    \textbf{(C)} Complementary cumulative occupancy distribution,
    $P(S\geq s)$, giving the fraction of factories containing
    at least $s$ active TFs over frames 0--100.
    Blue and orange denote reducing chromatin accessibility
    and reducing TF diversity, respectively.
    Factories contain at least two active TFs and at least one TU,
    and are identified as described in the text.
    Only trajectories reaching frame 100 contribute.
    Lines and shaded regions in B and C show means and standard
    errors across runs; distributions in C are first calculated
    separately for each run by pooling factory observations
    over the full analysed interval.
    }
    \label{fig:Fig6}
\end{figure*}
%These results fit the different changes each protocol makes to the binding landscape.
The reasons underlying these observations can be traced to the way in which the binding landscape changes in the two protocols.
First, reduced accessibility removes nonspecific attractive sites, which could concentrate recruited TFs in fewer factories.
Second, reduced TF diversity keeps these sites but changes which cognate TFs are available, which can change which TUs join factories without modifying factory size. %The larger radius under reduced accessibility accompanies the more highly occupied factories, but these measurements do not show that occupancy causes the larger radius.

The fixed conditions showed how many factories form and how crowded they are, but not which TUs they bring together or how this changes during differentiation.
We therefore calculated TU contact maps at the initial, early and final stages of differentiation (\fig{fig:Fig6}A).
Two TUs were in contact when closer than $1.8\sigma$.
TUs were ordered along the polymer, and the binary contacts were averaged over sampled frames and independent runs within each stage, so each matrix element is the contact probability of a TU pair.

The initial contact maps were similar in both protocols: contacts were mostly between TUs close along the polymer, with only sparse contacts between distant TUs (\fig{fig:Fig6}A). The maps diverged by the final stage.
Under reduced accessibility, contacts concentrated in localised patches of high probability, strengthening several regions near the diagonal and adding patches between TUs far apart along the polymer.
Under reduced TF diversity, contacts were spread more widely, with many lower-probability associations near and away from the diagonal.

Once again, these patterns may reflect the way in which each protocol changes TF-mediated bridging.
Under reduced accessibility, only some regions of the polymer can still recruit TFs through nonspecific sites.
Bridges could therefore form local contacts between the TUs in these regions,
giving mostly domains near the diagonal. %, and regions far apart along the polymer would give contacts away from it.
Under reduced TF diversity, only some TU colours still have a matching TF. These TUs can keep recruiting TFs specifically, while the others cannot. Because TUs of one colour are spread along the polymer, a shared TF species could bridge TUs that are far apart, giving rise to more non-local contacts.
%The remaining nonspecific sites could support the chromatin in between.
% The maps are consistent with two sources of selectivity: where the accessible sites lie, and which TF species remain.
%However, the maps measure spatial proximity, not the bridges that bring TUs together, so these explanations remain untested.
%Testing them would require resolving contacts by TU colour and accessibility region, together with the identities of the bridging TFs.

We also followed the mean number of active TFs per factory during differentiation (\fig{fig:Fig6}B).
Mean occupancy rose under both protocols, quickly at first and then more slowly, and ended higher under reduced accessibility than under reduced TF diversity.
The occupancy distributions pooled over frames 0--100 showed the same ordering: reduced accessibility gave a slightly larger share of highly occupied factories (\fig{fig:Fig6}C).
Pooling includes the early frames, when the two protocols had similar mean occupancies, which is why the gap in C is small.
%These measurements show that factories gained active TFs, but not whether TFs were recruited into existing factories or factories merged.

%Reduced accessibility favours fewer, more highly occupied factories in the fixed-state comparison and higher late-time occupancy during differentiation. Reduced TF diversity reorganises TU contacts and factory occupancy while retaining a mean factory radius close to the stem-like condition in fixed simulations. Transcriptional commitment is therefore accompanied by structural reorganisation, but not by a substantial change in factory spatial extent.

Therefore, while both protocols restricted transcriptional ON--OFF transitions in a similar way, the predicted three-dimensional organisation was different.
% Similar changes in transcriptional switching accompanied distinct patterns of factory organisation.
In the fixed-state simulations, reduced accessibility favoured fewer, more highly occupied factories, whereas reduced TF diversity kept factory extent close to the stem-like value.
During differentiation, the two protocols produced different TU contact patterns, and occupancy ended up higher under reduced accessibility.
%Additionally, transcriptional locking is accompanied by structural reorganisation, but not by a substantial change in factory size.

\section*{Discussion and Conclusions}

In this work, we used coarse-grained Langevin dynamics simulations of a simple chromatin polymer coupled to switching transcription factors to investigate how three-dimensional nuclear organisation and transcriptional dynamics evolve in a correlated way during cellular differentiation. Our results show that clustering via bridging-induced phase separation (BIPS) provides a purely physical mechanism to endow the system with transcriptional memory. Unlike classical models of epigenetic memory that rely on the propagation and biochemical recolouring of histone modifications~\cite{Dodd2007,Michieletto2016,Jost2018,Michieletto2018,Owen2023}, memory here is stored within the three-dimensional network of chromatin--TF clusters, or within transcription factories~\cite{Cook2026,Cook2026b}.

Mechanistically, differentiation is accompanied by a progressive reorganisation of transcription factories and a suppression of transitions between active and inactive states of transcription units (TUs).
Consequently, TUs become increasingly heterogeneous and commit to persistent ON or OFF states: we name this loss of dynamical plasticity ``transcriptional fossilisation''.
Our model predicts that differentiation reduces transcriptional noise and suppresses transcriptional bursting. Overall transcriptional activity is higher and more globally plastic in the stem-like state, consistent with single-cell transcriptomic observations~\cite{Ma2025}.
From a structural point of view, the model also aligns with experimental measurements of transcription factories.
When differentiation is driven by heterochromatinisation (reduced chromatin accessibility), the total number of factories diminishes while their characteristic spatial extent remains largely conserved~\cite{FaroTrindade2006}.
There is also a modest shift towards higher factory occupancy, reminiscent of enlarged clusters observed in differentiated mouse nuclei~\cite{Eskiw2011}.

Besides matching these experimental trends, the model provides a physical mechanism for why differentiation reduces cell-to-cell variability while locking in gene activity. In our simulations, cell-to-cell diversity rises transiently, similarly to the peak in fluctuations near transitions in statistical physics~\cite{Mojtahedi2016}, as independent realisations diverge into distinct transcriptional configurations, before declining as clusters coarsen and TUs become trapped in persistent ON or OFF states.
This provides a mechanistic link between BIPS-driven factory reorganisation and the decline in transcriptional noise and bursting observed upon commitment. Experimentally, this prediction could be tested by combining single-cell nascent RNA measurements (such as intron RNA-FISH or single-cell nascent sequencing across a differentiation time course) with live-cell or super-resolution imaging of RNA polymerase~II or key transcription factors, or pore-C experiments mapping out multi-way contacts and hence cluster composition~\cite{Dotson2022}. It would also be of interest to test our prediction that transcriptional bursting is enhanced in stem cells and declines upon differentiation. 
%cells undergoing commitment should exhibit a transient peak in inter-cellular expression heterogeneity followed by lower switching/bursting rates and fewer, more stable transcription factories, whereas perturbing cluster formation or TF turnover should restore transcriptional plasticity.

With respect to future computational research, our framework could be extended in several ways. Graph-theoretic information, such as identifying network motifs and regulatory architectures via the strions defined in~\cite{Cook2026c}, could provide additional characterisation of the way in which cluster connectivity evolves during commitment. Additionally, this polymer physics approach can be extended to investigate reprogramming~\cite{Ronquist2017}, or how pathological alterations in chromatin folding and factory stability drive transcriptional dysregulation in cellular senescence~\cite{Mizi2020} and disease~\cite{Danieli2024,Zhu2024,Olimpo2026}. Finally, connecting these dynamical trajectories more directly to quantitative Waddington landscapes~\cite{Cook2026,Cook2026b} and integrating sequence-specific, data-driven frameworks such as HiP-HoP~\cite{Chiang2024,Rico2022} will allow direct, locus-specific predictions of cell-fate stability across real genomes.

This work was supported by the Wellcome Trust (grant number 223097/Z/21/Z).

  % or plain, alpha, etc.
\bibliography{biblio}% Produces the bibliography via BibTeX.

\end{document}